\documentclass[10pt,twocolumn,nofootinbib,aps,prd]{revtex4-1}
\usepackage{dcolumn}
\usepackage{amsthm,amscd,amsmath,amssymb,amsfonts}
\usepackage{bm,latexsym}
\usepackage{xcolor}
\usepackage[colorlinks=true,linkcolor=blue,citecolor=blue,urlcolor=blue]{hyperref}

\def\be{\begin{equation}}
\def\ee{\end{equation}}
\def\bea{\begin{eqnarray}}
\def\eea{\end{eqnarray}}
\def\nn{\nonumber}
\def\p{\partial}

\def\cta2{\cos^2\theta}
\def\sta2{\sin^2\theta}
\def\Dta{\Delta_{\theta}}
\def\bH{\mathbf{H}}
\def\bK{\mathbf{K}}
\def\bW{\mathbf{W}}
\def\cB{\mathcal{B}}
\def\cV{\mathcal{V}}
\def\cN{\mathcal{N}}
\def\cP{\mathcal{P}}
\def\cK{\mathcal{K}}
\def\cS{\mathcal{S}}
\def\cA{\mathcal{A}}
\def\tA{\widetilde{A}}
\def\cF{\mathcal{F}}
\def\tF{\widetilde{F}}
\def\tcF{\widetilde{\cF}}

\def\cC{\mathcal{C}}
\def\cD{\mathcal{D}}
\def\tC{\widetilde{C}}
\def\tD{\widetilde{D}}
\def\tZ{\widetilde{Z}}
\def\tL{\widetilde{L}}
\def\Star1{\,\star\, 1\!\!1}

\begin{document}

\title{General 13-parameter non-extremal rotating charged AdS black holes with a cosmic
string in four-dimensional gauged STU supergravity}

\author{Shuang-Qing Wu$^1$}
\email{Contact author: sqwu@cwnu.edu.cn}
\author{Di Wu$^{1,2}$}
\email{wdcwnu@163.com, d277wu@uwaterloo.ca}
\affiliation{$^1$School of Physics and Astronomy, China West Normal University,
Nanchong, Sichuan 637002, People's Republic of China \\
$^2$Department of Physics and Astronomy, University of Waterloo, Waterloo,
Ontario N2L 3G1, Canada}

\date{\today}

\begin{abstract}
We construct a new exact thirteen-parameter family of solutions describing the general non-extremal
rotating charged AdS black hole with a cosmic string. This family has the largest number of independent
solution parameters in four-dimensional gauged STU supergravity to date. It contains the mass, NUT
charge, rotation, AdS radius, four distinct electric and four different magnetic charge parameters,
as well as a variable parameter $K$ that is responsible for the effect of the cosmic string. It
extends the Chow-Comp\`ere black hole in the ungauged case to include a nonzero total NUT charge,
a negative cosmological constant, and a cosmic string to account for the impact of the conical
singularities. The angular structure functions for our general non-extremal solution are written
explicitly in factorized form. Our solution encompasses all known non-extremal solutions of
this theory as special cases, which can be recovered by taking certain appropriate limits.
Even when the total NUT charge is set to zero, the metric at the event horizon still contains
conical defects at the north and south poles. In the absence of a total NUT charge, we investigate
its thermodynamics in the extended phase space and show that, in addition to the conventional terms,
the first law includes the $XdY$ term coming from the contributions of the dilaton-axion scalars
and work terms from the two cosmic string tension-length pairs that address the impact
of the conical defects. None of these additional terms enter the Smarr relation. For the general
nonextremal solution when the total NUT charge vanishes, we then demonstrate that both the massless
Klein-Gordon equation and the Hamilton-Jacobi equation are separable and obtain the associated rank-2
conformal Killing-St\"{a}ckel tensor.
\end{abstract}

\maketitle

\section{Introduction}

Exact black hole solutions in anti-de Sitter (AdS) spacetime are of considerable interest in
gravitational physics and the AdS/CFT correspondence, as they provide test backgrounds for
exploring the interplay between spacetime geometry, thermodynamics, and the dynamics of the
dual field theories \cite{LRR23-2}. A particularly rich class of such solutions arises in
four-dimensional $\cN=2$ STU gauged supergravity, which is a consistent truncation of the
maximal $\cN=8$, $SO(8)$ gauged supergravity and admits a consistent embedding in
eleven-dimensional supergravity \cite{NPB554-237,NPB558-96}. Its bosonic sector contains the
metric, four Abelian gauge fields, three dilatons, and three axions. The four gauge fields
admit eight independent electromagnetic charges, i.e., four electric and four magnetic. The
most general black hole solution in this theory is expected to involve thirteen parameters:
mass, NUT charge, rotation, acceleration, four electric charges, four magnetic charges, and
a nonzero cosmological constant.

Considerable progress has been made towards constructing nonextremal AdS black hole solutions with
the parameters outlined above. Static AdS black holes carrying four independent electric or magnetic
charges were obtained early on in Ref. \cite{NPB554-237}. The inclusion of rotation was first achieved
for pairwise equal-charge configurations \cite{NPB717-246}, followed by rotating solutions with only
one charge \cite{PRD83-121502,CQG28-032001} or two charges \cite{CQG28-175004}. A static
dyonic AdS black hole was constructed in Kaluza-Klein gauged supergravity \cite{JHEP1113033}.
Subsequently, Chow and Comp\`{e}re constructed static AdS black holes with eight independent
electromagnetic charges and generalized the rotating pairwise equal-charge solutions to include
magnetic charges \cite{PRD89-065003}. Related rotating solutions with different charge parameters
were also obtained in Refs. \cite{JHEP0114127,JHEP0916088}. The extension of the $D=4$ four-charge
Cveti\v{c}-Youm black hole solution \cite{PRD54-2612} to include a negative cosmological constant
was reported orally by the first author in 2015, but only recently announced \cite{2611.13151}.
Several years ago, soon after the 2015 report, we successfully constructed by brute force the most general rotating
charged AdS$_4$ solution with four unequal pairs of electromagnetic charge parameters.
This solution generalizes the generic Chow-Comp\`{e}re solution \cite{PRD90-025029}.
It remained unreported because it took us several years to factorize the angular quartic
function into two quadratic functions and because the conical defects had not been
fully addressed. In recent months, the
extensions of the $D=4$ four-charge Cveti\v{c}-Youm solution and the eight-charge Chow-Comp\`{e}re
solution without a total NUT charge to the gauged AdS case have been constructed
in Refs. \cite{2611.13074,2611.36471,2611.41150} with extensive use of AI tools.

Beyond the electromagnetic charges and rotation, the inclusion of a nonzero NUT charge further
enriches the geometry of AdS black holes. The NUT charge is often interpreted as the dual mass,
and its presence gives rise to Misner strings and modifies the global structure of the spacetime
\cite{JMP4-924}. Within gauged STU supergravity and its consistent truncations, rotating AdS
black hole solutions with an independent NUT parameter have been constructed for several
restricted charge configurations, including pairwise equal-charge \cite{NPB717-246}, single-charge
\cite{CQG28-032001}, two-charge \cite{CQG28-175004}, and pairwise equal electric and magnetic
charge configurations \cite{PRD89-065003}. In ungauged STU supergravity, Chow and Comp\`{e}re
constructed the general eight-charge rotating black hole solution with a nonzero NUT charge by
exploiting the $SO(4,4)$ symmetry \cite{CQG31-022001,PRD90-025029}.

In this paper, we present a general thirteen-parameter rotating NUT-AdS black hole solution
in gauged STU supergravity. We also investigate its thermodynamics in the absence of a total
NUT charge, including the impact of the conical defects and the scalar contributions to the
first law. We further examine the separability of the Hamilton-Jacobi and massless Klein-Gordon
equations. The paper is organized as follows. In Section II, we briefly review the bosonic action
of $D=4$ gauged STU supergravity and specify our conventions for generalized electromagnetic duality.
In Section III, we present the general solution, including the metric, gauge potentials and their
electromagnetic duals, and scalar fields. In Section IV, we recover various previously known
black hole solutions by taking appropriate limits of our general solution. We discuss the case of
vanishing total NUT charge in detail. In Section V, we examine the horizon geometry and asymptotic behavior. In Section VI, we investigate the thermodynamic properties of
the eight-charge rotating AdS black holes in the absence of a total NUT charge and examine the
first law and Smarr relation in the extended phase space. In Section VII, we study the separability
of the Hamilton-Jacobi and massless Klein-Gordon equations. Section VIII concludes our paper. The
explicit expressions for the charge-dependent coefficients in the general solution are collected
in Appendix \ref{app:coeffs}.

\section{Lagrangian and generalized electromagnetic duality}

The four-dimensional STU model is an $\cN=2$ supergravity theory coupled to three vector
multiplets with a pre-potential formalism. Following the convention of Refs. \cite{NPB717-246,
PRD90-025029,PRD89-065003}, we write the gauged Lagrangian for its bosonic sector as
\be\begin{aligned}\label{eq:lagrangian}
\mathcal{L}={}& R\Star1 +g^2\sum_{i=1}^3\big[e^{-\varphi_i}
 +e^{\varphi_i}\big(1 +\chi_i^2\big)\big]\Star1 \\
& -\frac{1}{2}\sum_{i=1}^3\big({^\star\!}d\varphi_i\wedge d\varphi_i
 +e^{2\varphi_i}\,{^\star\!}d\chi_i\wedge d\chi_i\big) \\
& -\frac{1}{2}\big(X_1{^\star\!}\cF_1\wedge\cF_1
 +X_2{^\star\!}\tcF_2\wedge\tcF_2 +X_3{^\star\!}\tcF_3\wedge\tcF_3 \\
& +X_4{^\star\!}F_4\wedge F_4\big) +\chi_1\big(\cF_1\wedge F_4 +\tcF_2\wedge\tcF_3\big)\, ,
\end{aligned}\ee
where its parity term can also be written as $\chi_1(F_1 \wedge F_4 +\tF_2\wedge \tF_3)$. Here $R$
is the Ricci scalar curvature, and $\varphi_i$ and $\chi_i$ ($i=1,2,3$) are the dilatonic and axionic
scalar fields, respectively. The cosmological constant is $\Lambda = -3g^2 = -3/\ell^2$, where
$g=1/\ell$ is the gauge coupling constant expressed in terms of the AdS radius $\ell$. The scalar
functions $X_I$ ($I=1,2,3,4$) are defined as
\be\begin{aligned}
X_1&= e^{-\varphi_1 +\varphi_2 +\varphi_3}\, ,\quad
X_2= e^{-\varphi_1 +\varphi_2 -\varphi_3}\, , \\
X_3&= e^{-\varphi_1 -\varphi_2 +\varphi_3}\, ,\quad
X_4= e^{-\varphi_1 -\varphi_2 -\varphi_3}\, .
\end{aligned}\ee

We first define two sets of field strengths: $F_I=dA_I$ and $\tF_I=d\tA_I$, where $A_I$ and
$\tA_I$ denote the gauge potentials and their electromagnetic duals. Then the Lagrangian
\eqref{eq:lagrangian} is written in terms of the field strengths of the potentials $A_1$, $\tA_2$,
$\tA_3$, and $A_4$ through the following combinations:
\be\begin{aligned}
\cF_1&= F_1 +\chi_2\tF_3 +\chi_3\tF_2 -\chi_2\chi_3 F_4\, , \\
\tcF_2&= \tF_2 -\chi_2 F_4\, ,\quad \tcF_3 = \tF_3 -\chi_3 F_4\, ,
\end{aligned}\ee
and the corresponding combinations in the dual description are
\be\begin{aligned}
\tcF_4&= \tF_4 -\chi_2 F_2 -\chi_3 F_3 -\chi_2\chi_3\tF_1\, , \\
\cF_3&= F_3 +\chi_2\tF_1\, ,\quad \cF_2 = F_2 +\chi_3\tF_1\, .
\end{aligned}\ee
The two sets of field strengths are related on shell via the following generalized electromagnetic
duality relations
\be\begin{aligned}\label{gemd}
X_1{^\star\!}\cF_1 +\chi_1 F_4 &= \tF_1\, ,\quad
X_2{^\star\!}\tcF_2 +\chi_1\tcF_3 = -\cF_2\, , \\
X_3{^\star\!}\tcF_3 +\chi_1\tcF_2 &= -\cF_3\, ,\quad
X_4{^\star\!}F_4 +\chi_1\cF_1 = \tcF_4\, ,
\end{aligned}\ee
which help us find explicit expressions for the eight gauge potentials that will be displayed
below.

\section{General rotating charged NUT-AdS$_4$ solution with thirteen independent solution
parameters}\label{sec:solution}

We now present our general nonextremal rotating charged NUT-AdS$_4$ black hole solution, which
has the largest number of independent solution parameters within the gauged STU theory to date.

\subsection{Metric}

The line element can be written in several equivalent forms. One suggestive form is expressed
in terms of timelike dimensional reduction:
\be\begin{aligned}\label{eq:wwgm}
ds^2={}&-\frac{H}{\sqrt{W}}
 \Big(\frac{dt}{\sqrt{\Xi}} +\frac{\omega_3}{H\sqrt{K}}d\phi\Big)^2 \\
& +\sqrt{W}\Big(\frac{dr^2}{\Delta(r)}+\frac{d\theta^2}{\Dta}
 +\frac{\Delta(r)\Dta\sta2}{H{}K}d\phi^2\Big) \, ,
\end{aligned}\ee
where the warping function $W = U(U+4V) +4L^2$ is given in terms of three functions $U$, $V$,
and $L$ as follows:

\begin{align}\label{eq:UVL}
U &= r^2-2mr-n_0^2+a^2\cta2\, ,\nn\\
V &= (m\mu_1+n_0\mu_2)r  +(n_0\mu_1-m\mu_2)(n_0 \nn\\
 &\quad +a\cos\theta) +\big(m^2+n_0^2\big)\cC\, ,\\
L &= N(n_0+a\cos\theta)+(m\nu_2-n_0\nu_1)r \nn\\
 &\quad +2\big(m^2+n_0^2\big)\cD \equiv L_0(r) +Na\cos\theta\, . \nn
\end{align}
Here $m$, $n_0$, and $a$ are the mass, NUT, and rotation parameters of the vacuum Kerr-NUT
solution, respectively. The dimensionless coefficients $\mu_1$, $\mu_2$, $\nu_1$, $\nu_2$,
$\cC$, and $\cD$ depend only on the eight charge parameters $\delta_I$ and $\gamma_I$ ($I=
1,2,3,4$), which parameterize the electric and magnetic charges. Their explicit expressions
are almost identical to those in the ungauged case and are given in Eqs. \eqref{eq:app-mu1}-
\eqref{eq:app-C} of Appendix \ref{app:coeffs}. The total NUT charge $N=m\nu_1 +n_0\nu_2$ is
the same as that of the Chow-Comp\`ere solution and reduces to the NUT parameter of
the vacuum Kerr-NUT solution with $N=n_0$ in the uncharged case with $\mu_1=\nu_2=1$ and
$\mu_2=\nu_1=0$.

The radial and angular functions in the metric \eqref{eq:wwgm} after factorization
take the following forms:
\begin{align}
\Delta(r) &= \big(r^2 -2mr +a^2 -n_0^2 -4N^2a^2z_0\big) \nn\\
&\quad\times \big[1 +g^2\big(\bK(r) -4N^2b_0 +4N^2a^2z_0\big)\big] \nn\\
&\quad +4g^2\big[L_0(r) +2(n_0\mu_1 -m\mu_2)Na^2z_0\big]^2\, , \\
\Dta\sta2 &= (\sta2 -4N^2z_0)\big[1 -g^2h_1(\theta)\big] +g^2h_2(\theta)^2 \nn\\
& \equiv \sta2\big(1 -g^2\big[h(\theta) +4N^2(1+b_0)\big]\big) +4g^2N^2w\, , \nn
\end{align}
where either $b_0 = 0$ or $b_0 = -1$ can be taken for convenience, $\Xi = 1 -g^2(a^2 +4N^2b_0)$,
and $z_0$ satisfies a quadratic equation for $w=0$ as follows:\footnote{It took us quite a long
time (ranging from 2015/2/17 to 2018/8/9) to factorize the quartic angular function
into a product of two quadratic functions by setting $w=0$.}
\begin{align}
w = 1 -g^{-2}\Xi z_0 +4\big[(n_0\mu_1 -m\mu_2)^2 -N^2\big]a^2z_0^2 \, .
\end{align}

The remaining functions in the line element are
\be\begin{aligned}
H &= \Delta(r)\big[1 -g^2h_1(\theta)\big] -a^2\Dta\sta2 \\
 &\quad \times\big[1 +g^2\big(\bK(r) -4N^2b_0 +4N^2a^2z_0\big)\big]\, , \nn\\
\omega_3&= \Delta(r)h_2(\theta) +2a\Dta\sta2 \\
 &\quad \times\big[L_0(r)+2(n_0\mu_1-m\mu_2)Na^2z_0\big]\, ,
\end{aligned}\ee
where we have defined two radial functions:
\be\begin{aligned}\label{eq:KL0}
\bK(r)& = r^2 -2mr -n_0^2 +4(m\mu_1+n_0\mu_2)r \\
 &\quad +4n_0(n_0\mu_1-m\mu_2) +4(m^2+n_0^2\big)\cC\, , \\
L_0(r)&= Nn_0 +(m\nu_2-n_0\nu_1)r +2\big(m^2+n_0^2\big)\cD\, ,
\end{aligned}\ee
and four angular functions:
\be\begin{aligned}\label{eq:ang-hs}
h(\theta) &= 4(n_0\mu_1-m\mu_2)a\cos\theta +a^2\cta2\, , \\
h_1(\theta) &= h(\theta) +4N^2b_0 -4N^2a^2z_0\, , \\
h_2(\theta) &= 2N\cos\theta -4(n_0\mu_1 -m\mu_2)Naz_0\, , \\
h_3(\theta) &= a\sta2 -4N^2az_0\, .
\end{aligned}\ee
It follows from Eqs. \eqref{eq:UVL}, \eqref{eq:KL0}, and \eqref{eq:ang-hs} that $U+4V = \bK(r)
+h(\theta)$ and $L = L_0(r) +Na\cos\theta$. Here $b_0$ and $z_0$ are two auxiliary constants
that should not be viewed as two solution parameters, with $b_0$ dimensionless and $z_0$ having
dimensions of inverse length squared. $b_0$ is used to cast the solution into a simpler
form, while $z_0$ is introduced to factorize the quartic angular function. For fixed
$b_0$ and $z_0$, the solution is specified by a total of thirteen independent parameters: $m$,
$n_0$, $a$, $g$, eight distinct charge parameters $\delta_I$ and $\gamma_I$, and a variable
parameter $K$ responsible for the impact of the cosmic string.

\subsection{Gauge potentials and their duals}

To simplify the expressions for the four gauge potentials and their electromagnetic duals, let us
introduce the following two one-forms
\begin{align}
\cA &= \frac{1 -g^2h_1(\theta)}{W\sqrt{\Xi}}dt +\frac{h_2(\theta)}{W\sqrt{K}}d\phi\, ,\nn\\
\cB &= -\frac{g^2ah_2(\theta)}{W\sqrt{\Xi}}dt +\frac{h_3(\theta)}{W\sqrt{K}}d\phi\, , \nn
\end{align}
with which the eight potentials can be compactly expressed as
\begin{align}\label{eq:gps1}
A_I &= (UZ_I -2L\zeta_I)\cA +\big[2LZ_I +(U+4V)\zeta_I\big]\cB\nn\\
 &\quad +\cos\theta\Big(\frac{g^2a\beta_I}{\sqrt{\Xi}} dt
 +\frac{P_I}{\sqrt{K}}d\phi\Big)\, ,\\
\tA_I &= (UY_I +2L\psi_I)\cA +\big[2LY_I -(U+4V)\psi_I\big]\cB \nn\\
 &\quad +\cos\theta\Big(\frac{g^2a\alpha_I}{\sqrt{\Xi}} dt
 -\frac{Q_I}{\sqrt{K}}d\phi\Big)\, , \label{eq:gps2}
\end{align}
in which the sixteen auxiliary functions $\zeta_I$, $\psi_I$, $Z_I$, and $Y_I$ are
\be\begin{aligned}\label{eq:pfs}
\zeta_I &= P_I(n_0 +a\cos\theta) -\alpha_I r
 -4\big(m^2+n_0^2\big)\frac{\p\cD}{\p\delta_I}\, , \\
\psi_I &= Q_I(n_0 +a\cos\theta) -\beta_I r -4\big(m^2+n_0^2\big)\tD_I\, , \\
Z_I &= Q_I r +\beta_I(n_0 +a\cos\theta)
 +2\big(m^2+n_0^2\big)\frac{\p\cC}{\p\delta_I}\, , \\
Y_I &= P_I r +\alpha_I(n_0 +a\cos\theta) +2\big(m^2+n_0^2\big)\tC_I\, .
\end{aligned}\ee
$Q_I$ and $P_I$ are the four electric and four magnetic charges in the ungauged case, respectively,
while $\alpha_I$ and $\beta_I$ are auxiliary coefficients entering the gauge potentials. They
are given by
\be\begin{aligned}
Q_I &= m\rho_{1I} +n_0\rho_{2I}\, ,\quad
P_I = m\pi_{1I} +n_0\pi_{2I}\, , \\
\alpha_I &= n_0\pi_{1I} -m\pi_{2I}\, ,\quad
\beta_I = n_0\rho_{1I} -m\rho_{2I}\, ,
\end{aligned}\ee
where
\be\label{eq:cds}
\rho_{kI} = 2\frac{\p\mu_k}{\p\delta_I}\, ,\quad
\pi_{kI} = -2\frac{\p\nu_k}{\p\delta_I}\, ,\quad (k=1,2)\, .
\ee
The explicit expressions for $\tC_I$ and $\tD_I$ are given in Eqs. \eqref{eq:apDd}-\eqref{eq:apCd}
of Appendix \ref{app:coeffs}, and those for $\rho_{kI}$ and $\pi_{kI}$ in Eqs. \eqref{eq:app-rho}-%
\eqref{eq:app-pi2}. All these coefficients depend only on the charge parameters. The field strengths
derived from these potentials must satisfy the generalized electromagnetic duality relations
\eqref{gemd}. In fact, it is relatively simple to obtain explicit expressions for the eight
gauge potentials via these duality relations.

\subsection{Scalar fields}

The three dilatons and three axions retain their forms from the ungauged case:
\be\begin{aligned}\label{eq:gfs}
e^{\varphi_i} &= \frac{r^2 +(n_0 +a\cos\theta)^2 +2g_i}{\sqrt{W}}\, , \\
\chi_i &= \frac{2f_i}{r^2 +(n_0 +a\cos\theta)^2 +2g_i}\, ,
\end{aligned}\ee
where the functions $f_i$ and $g_i$ ($i=1,2,3$) are given by
\be\begin{aligned}\label{eq:sfs}
f_i &= [mr+n_0(n_0 +a\cos\theta)]\xi_{1i} +[m(n_0 \\
 &\quad +a\cos\theta) -n_0r]\xi_{2i} +2\big(m^2+n_0^2\big)\xi_{3i}\, , \\
g_i &= [mr +n_0(n_0 +a\cos\theta)]\eta_{1i} +[m(n_0 \\
 &\quad +a\cos\theta) -n_0r]\eta_{2i} +2\big(m^2+n_0^2\big)\eta_{3i}\, .
\end{aligned}\ee
The coefficients $\xi_{ki}$ and $\eta_{ki}$ ($k=1,2,3$) depend only on the charge parameters.
Their explicit expressions are given in Eqs. \eqref{eq:app-xi1}-\eqref{eq:app-eta3} of Appendix
\ref{app:coeffs}. Equations \eqref{eq:wwgm}, \eqref{eq:gps1}, \eqref{eq:gps2}, and \eqref{eq:gfs}
specify the metric and all matter fields of the solution.

It is clear that our solution takes a very complicated form due to a nonzero total NUT charge
and becomes relatively simple when the total NUT charge is turned off. The number
of independent solution parameters then decreases to twelve. In this special case ($N=0$), the solutions presented
in two recent preprints \cite{2611.36471} and \cite{2611.41150} can be reproduced as a subclass
of ours when $K$ is simultaneously set to $K =\Xi = 1 -g^2a^2$. However, even though the total
NUT charge vanishes, there are still two conical defects at the north and south poles of the event
horizon. Neither preprint has dealt with them from a thermodynamic perspective.

\section{Special cases}

We now consider several special cases of the general solution presented in Sec. \ref{sec:solution}.

\textbf{(A) The case without a total NUT charge.} First, we consider an important subclass where
the total NUT charge vanishes ($N=m\nu_1 +n_0\nu_2=0$), which gives a constraint condition $n_0 =
-m\nu_1/\nu_2$ ($\nu_2\ne 0$) that reduces the number of independent solution parameters by one. For
later convenience, we rewrite the metric and the gauge potentials $A_I$ and $\tA_I$ ($I = i,4$) as
\bea
ds^2 &=& -\frac{\bH\Dta}{\sqrt{\bW}}\Big[\frac{dt}{\sqrt{\Xi}}
 +\frac{2\omega(r)}{\bH\sqrt{K}} a\sta2\, d\phi\Big]^2 \nn \\
&& +\sqrt{\bW}\Big[\frac{dr^2}{\Delta(r)} +\frac{d\theta^2}{\Dta}
 +\frac{\Delta(r)}{\bH{}K}\sta2\, d\phi^2\Big] \quad \label{ms1} \\
&=& -\frac{U}{\sqrt{\bW}} \Big[\frac{\Dta}{\sqrt{\Xi}} dt
 +\frac{2\omega(r)a\sta2}{U\sqrt{K}} d\phi\Big]^2 \nn\\
&& +\sqrt{\bW}\Big[-\frac{g^2\Dta}{\Xi} dt^2
 +\frac{dr^2}{\Delta(r)} +\frac{d\theta^2}{\Dta} \nn\\
&&\quad +\frac{U +a^2\sta2}{U{}K}\sta2\, d\phi^2\Big] \, , \label{ms2} \\
A_I &=& \frac{-2L_I\omega(r) +Z_I U}{\bW\sqrt{\Xi}}\Dta\, dt \nn\\
&& +\frac{2Z_I\omega(r) +L_I (U +4V)}{\bW\sqrt{K}}a\sta2\, d\phi \nn\\
&& +\cos\theta\Big(\frac{g^2a\beta_I}{\sqrt{\Xi}}dt
 +\frac{P_I}{\sqrt{K}}d\phi\Big) \, , \label{gps} \\
\tA_I &=& \frac{2\tL_I\omega(r) +\tZ_I U}{\bW\sqrt{\Xi}}\Dta\, dt \nn\\
&& +\frac{2\tZ_I\omega(r) -\tL_I (U +4V)}{\bW\sqrt{K}}a\sta2\, d\phi \nn\\
&& +\cos\theta\Big(\frac{g^2a\alpha_I}{\sqrt{\Xi}}dt
 -\frac{Q_I}{\sqrt{K}}d\phi\Big) \, , \label{tgps}
\eea
where \{$U, V, \bK(r), h(\theta), Q_I, P_I, \alpha_I, \beta_I, Z_I$\} and \{$L_I = \zeta_I,
\tL_I = \psi_I, \tZ_I = Y_I$\} are given as before, while
\bea
\bW &=& U^2 +4UV +4\omega(r)^2 \, , \quad \Xi = 1 -g^2a^2\, , \\
\bH &=& \Delta(r) -a^2\sta2\big[1 +g^2\bK(r)\big] \nn\\
&=& \big[1 +g^2\bK(r)\big]U +4g^2\omega(r)^2 \, , \\
\Delta(r) &=& \big(r^2 +a^2 -2mr -n_0^2\big) \nn\\
&&\times \big[1 +g^2\bK(r)\big] +4g^2\omega(r)^2 \, , \\
\Dta &=& 1 -4g^2va\cos\theta -g^2a^2\cta2 \, , \\
\omega(r) &=& (m\nu_2 -n_0\nu_1)r +2\big(m^2 +n_0^2\big)\cD \nn\\
&\equiv& L_0(r)|_{N=0}\, ,
\eea
in which we have set $v = n_0\mu_1 -m\mu_2$ for brevity. The three dilatons and three axions are
still given as in the previous section.

It is worth saying a few words about the construction of our solution. Although our solution
was initially constructed using the timelike reduction ansatz (\ref{ms1}) by brute-force
computation to find the explicit expressions for the three functions $\bH$, $\Delta(r)$ and $\Dta$,
the suggestive metric form presented in (\ref{ms2}) and the potentials ($A_I, \tA_I$) remind us
that we need only find the two structure functions $\Delta(r)$ and $\Dta$ by solving two simpler
components of Einstein's equations, and the gauge potentials ($A_I, \tA_I$) given in (\ref{gps})
and (\ref{tgps}) can be obtained directly from the generalized duality relations (\ref{gemd}). This
experience with educated guesswork helps us to construct some interesting solutions describing
rotating AdS$_4$ black holes in gauged supergravity once their rotating counterparts
in the corresponding ungauged theory have been obtained via the solution-generating technique.
Constructing rotating charged AdS solutions in
gauged supergravity is a very difficult task, and no simple technique is available. Therefore,
our ansatz provides a new strategy to construct new rotating charged AdS$_4$ solutions with
the other three typical pre-potentials of the gauged STU model. Incidentally, our expressions are
much more concise than those found with the help of AI tools in two recent preprints \cite{2611.36471}
and \cite{2611.41150}, where various special cases have been classified, simply because our expressions
directly reduce to their counterparts in the Chow-Comp\`ere solution in the ungauged theory.

Below we just list some special cases of our general solution and its subclass mentioned above.

\textbf{(B) Uncharged case.} If we set $\delta_I=\gamma_I=0$ and also $N = n_0 = 0$, all gauge
fields and scalar fields vanish. If we further set $K = \Xi = 1 -g^2a^2$, the metric reduces to the
conventional Kerr-AdS$_4$ metric with the replacement of the mass parameter $m\to m\Xi$, as shown in
Ref. \cite{2611.13151}. If, however, the NUT charge parameter $n_0$ is not turned off, the metric
reduces to the canonical form of the Kerr-NUT-AdS$_4$ solution after appropriate coordinate
transformations of ($t, \phi$).

\textbf{(C) Ungauged case ($g = 0$).} If we take $K=1$, $g\to 0$ and $z_0\to 0$ with $b_0$ finite,
our general solution recovers the general eight-charge Chow-Comp\`ere solution with a nonzero total
NUT charge in ungauged STU supergravity \cite{CQG31-022001,PRD90-025029}.

\textbf{(D) Static eight-charge AdS$_4$ black holes.} Setting $a=N=0$ yields $H=\Delta$, $\omega_3=0$,
$K=\Xi=1$, and $\Dta=\sta2$. The radial function becomes $\Delta(r) = r^2 -2mr -n_0^2 +g^2\hat{W(}r)$,
and the solution reduces to that of the static eight-charge AdS$_4$ black holes with spherical
horizons in Ref. \cite{PRD89-065003}. On the other hand, if the total NUT charge is not turned off,
the static solution describes the general eight-charge nonextremal NUT-AdS$_4$ black hole in the
gauged STU model.

\textbf{(E) Four-charge rotating AdS$_4$ black holes.} Setting $\gamma_I=0$ ($I=1,2,3,4$) and
$n_0=0$ yields $N=0$. If we further set $K=\Xi=1-g^2a^2$, our general solution reproduces the regular
four-charge rotating AdS$_4$ black holes recently reported in Refs. \cite{2611.13151,2611.13074}.
In this case, neither the Misner string nor the conical defect is present on the symmetry axes.

\textbf{(F) Pairwise equal-charge rotating AdS$_4$ black holes.} For $(\delta_3,\delta_4) =
(\delta_2,\delta_1)$ and $(\gamma_3,\gamma_4) = (\gamma_2,\gamma_1)$, the coefficients satisfy
$\nu_1=-\mu_2$, $\nu_2=\mu_1$, and $\cC=2\cD$. Thus $L=V$ and $W=(U+2V)^2$. The further restriction
to the $N=0$ and $K=\Xi=1-g^2a^2$ case gives the charge configuration of the rotating AdS$_4$ black
holes with two electric and two magnetic charges in the U(1)$^2$ truncation \cite{PRD89-065003}.
However, an exact match needs to be established explicitly for all fields and coordinate conventions of that
solution. A subclass of this family would encompass the solutions to the gauged Einstein-Maxwell-
dilaton-axion theory \cite{PRD102-044007,PRD103-044014} and their NUT extensions \cite{PRD111-104011}.

\textbf{(G) Dyonic rotating Kaluza-Klein AdS$_4$.} Setting $\delta_2=\delta_3=\delta_4=0=\gamma_2=
\gamma_3=\gamma_4$ leaves a single electric and a single magnetic charge parameter. For $N=0$, $n_0
=m\tanh\delta_1\sinh\gamma_1$, and $Q_I=P_I=0$ for $I=2,3,4$, the corresponding configuration encompasses
an AdS$_4$ extension of the rotating dyonic Rasheed-Larsen black hole solution \cite{NPB454-379,NPB575-211}
and the static AdS$_4$ solutions \cite{JHEP1113033} of gauged Kaluza-Klein supergravity.
If the total NUT charge does not vanish when we set $g=0$ and $K=1$, then the rotating dyonic Nutty
Kaluza-Klein black hole in Ref. \cite{PRD103-064045} is recovered. However, some appropriate parameter
identifications and possible coordinate transformations must be made between them.

\section{Horizon geometry and asymptotic infinity}

In order to investigate the thermodynamics in the absence of a total NUT charge ($N=0$), which
imposes the constraint $n_0 = -m\nu_1/\nu_2$ with $\nu_2\ne 0$, we assume that the
azimuthal coordinate $\phi$ has the conventional period of $2\pi$, $\Xi=1-g^2a^2 > 0$, and $\Dta=
1 -g^2h(\theta) = 1 -4g^2va\cos\theta -g^2a^2\cta2 > 0$, where $v = n_0\mu_1 -m\mu_2$.

At the event horizon $r_+$, which is the largest real root of $\Delta(r)=0$, the line element
of its two-dimensional spherical cross section reads
\be
d\sigma^2 = \sqrt{\bW(r_+,\theta)}\Big(\frac{d\theta^2}{\Dta} +\frac{F_h\sta2}{K}d\phi^2\Big) \, ,
\ee
where $\bW(r_+,\theta) = \bW|_{r=r_+}$, and
\be
F_h = \frac{\omega(r_+)^2\Dta}{\big[1 +g^2\bK(r_+)\big]\bW(r_+,\theta)} \, .
\ee

One can show that $F_h = 1$ at the north and south poles ($\theta=0,\pi$), so that the cross-sectional metric becomes
\be
d\sigma^2 = \sqrt{W(r_+,\theta)}\Big(\frac{d\theta^2}{\Dta}
 +\frac{\sta2}{K}d\phi^2\Big)\Big|_{\theta=0,\pi} \, ,
\ee
which implies that there are conical defects at the two poles with different conical deficits:
$\delta_{\pm} = 2\pi(1 -\sqrt{\Xi_{\mp}}/\sqrt{K})$, where $\Xi_{\mp} = \Xi\mp 4g^2va$. Thus,
as in the C-metric case, the cosmic string tensions at the two poles are different and are
given by
\begin{align}
\mu_{\pm} = \frac{\delta_{\pm}}{8\pi} = \frac{1}{4} -\frac{\sqrt{\Xi_{\mp}}}{4\sqrt{K}} \, .
\end{align}
It is obvious that one cannot eliminate both conical singularities simultaneously by adjusting
the parameter $K$ or choosing a specific value of $K$ such as $K=1$ or $K=\Xi$.

Therefore, in general, the shape of the event horizon is a spindle. Here we introduce the cosmic
string, namely, an additional variable $K$, to account for the impact of two conical singularities,
as in the accelerating black hole solution \cite{JHEP0419096}. There are other possible ways
to cope with the conical defect without the inclusion of a variable $K$. For example, one can impose
another constraint condition $v=n_0\mu_1 -m\mu_2 = 0$ (assuming $ga\ne 0$). Combined with
the requirement $N=m\nu_1 +n_0\nu_2 =0$, this reduces the number of independent solution parameters to
a total of ten. Another way to treat the conical singularity is to consider the discretization of
the spindle \cite{JHEP1026214} by imposing more constraints, for instance, fixing $d\mu_{\pm}=0$
\cite{EPJC83-1095}.

On the other hand, the solution without a total NUT charge ($N=0$) is asymptotically AdS$_4$. Its
boundary 3-metric takes the form
\begin{align}
\frac{ds^2}{r^2} \mapsto -\frac{g^2\Dta}{\Xi}dt^2 +\frac{d\theta^2}{\Dta} +\frac{\sta2}{K}d\phi^2\, ,
\end{align}
with a radial normal vector $n^r = gr^2$. Furthermore, its asymptotic frame is nonrotating at infinity.

\section{Thermodynamics in the absence of a total NUT charge}

\subsection{Thermodynamic quantities}

We now investigate the thermodynamic properties of the outer event horizon in the case of a vanishing
total NUT charge. The entropy, temperature, and angular velocity at the event horizon are, respectively,
\be\begin{aligned}
S &= \frac{2\pi\omega(r_+)}{\sqrt{[1 +g^2\bK(r_+)]K}}\, ,\\
T &= \frac{\sqrt{1+g^2\bK(r_+)}}{8\pi \omega(r_+)\sqrt{\Xi}}\,\Delta'(r_+)\, ,\nn\\
\Omega &= a\sqrt{K}\frac{1+g^2\bK(r_+)}{2\omega(r_+)\sqrt{\Xi}}\, ,
\end{aligned}\ee
where we take the physical branch with $\omega(r_+)>0$.

The conformal completion method provides a definition of the asymptotic conserved charges in AdS
spacetime \cite{PRD73-104036}, by which the mass and angular momentum can be calculated as

\be
M = \frac{m\mu_1+n_0\mu_2}{\sqrt{\Xi{}K}}\, ,\quad
J = a\frac{m\nu_2 -n_0\nu_1}{K} \, ,
\ee
which recover the AMD expressions in the four-charge limit \cite{2611.13151}. The four electric
and four magnetic charges can be computed from the fluxes of $\tF_I$ and $F_I$ as
\be
\bar Q_I = \frac{Q_I}{4\sqrt{K}}\, ,\quad \bar P_I = \frac{P_I}{4\sqrt{K}}\, .
\ee

The contractions of the gauge potentials given by Eqs. \eqref{gps} and \eqref{tgps}
with the horizon generator $\p_t +\Omega\p_\phi$ are constant on the horizon, thus giving the
electrostatic and magnetostatic potentials:
\begin{align}
\Phi_I &= \frac{1 +g^2\bK(r_+)}{2\omega(r_+)\sqrt{\Xi}}
\Big[\alpha_I r_+ -P_I n_0 +4\big(m^2+n_0^2\big)\frac{\p\cD}{\p\delta_I}\Big]\nn\\
&\quad -\frac{g^2}{\sqrt{\Xi}}\Big[Q_I r_+ +\beta_I n_0
 +2\big(m^2+n_0^2\big)\frac{\p\cC}{\p\delta_I}\Big]\, ,\nn\\
\Psi_I &= \frac{1 +g^2\bK(r_+)}{2\omega(r_+)\sqrt{\Xi}}
\big[Q_I n_0 -\beta_I r_+ -4\big(m^2+n_0^2\big)\tD_I\big]\nn\\
&\quad -\frac{g^2}{\sqrt{\Xi}}\big[P_I r_+ +\alpha_I n_0
 +2\big(m^2+n_0^2\big)\tC_I\big]\, ,
\end{align}
where Eq. \eqref{eq:pfs} has been used. In our gauge choice, the contribution at infinity
vanishes identically.

\subsection{First law and Smarr relation}

In the extended thermodynamic state space, the cosmological constant defines the pressure
$\cP=3g^2/(8\pi)$. The proposed first law and Smarr relation for the $N=0$ family take the
following complete forms:
\begin{align}
dM &= T\,dS +\Omega\,dJ +\cV\,d\cP -X\,dY -\lambda_+d\mu_+ -\lambda_-d\mu_- \nn \\
 & +\sum_{I=1}^4(\Phi_I\,d\bar Q_I +\Psi_I\,d\bar P_I)\, ,\\
M &= 2TS +2\Omega J -2\cV\cP +\sum_{I=1}^4(\Phi_I\bar Q_I +\Psi_I\bar P_I)\, ,
\end{align}
where the expression for the pressure-conjugate volume can be obtained from the Smarr relation as
\begin{align}
\cV ={}&\frac{\pi}{3\sqrt{\Xi{}K}}\bigg\{4(m\mu_1+n_0\mu_2)\bK(r_+) +4\big(r_+^2-2mr_+\nn\\
 & +a^2-n_0^2\big)(r_+ -m +2m\mu_1 +2n_0\mu_2) \nn\\
 &\quad -\sum_{I=1}^4\Big[\big(Q_I^2 +P_I^2\big)r_+ +(Q_I\beta_I +P_I\alpha_I)n_0\nn\\
 &\qquad +2\big(m^2+n_0^2\big)\Big(Q_I\frac{\p\cC}{\p\delta_I} +P_I\tC_I\Big)\Big]\bigg\}\, .
\end{align}

The contribution from the dilatons and axions to the first law is much more involved than the $XdY$
term introduced for the static dyonic AdS black hole \cite{JHEP1113033}. It can be shown that
in the present case, the $XdY$ term arising from the scalar contribution consists of several
parts:
\begin{align}
X\,dY &= \frac{g^2}{12\sqrt{\Xi{}K}}\sum_{i=1}^3\Big\{\frac{1}{2}(m\mu_1+n_0\mu_2-m)
 d\big(\Sigma_{1i}^2 +\Xi_{1i}^2\big) \nn\\
&\quad -\big(\Sigma_{1i}^2 +\Xi_{1i}^2\big)d(m\mu_1+n_0\mu_2-m) +2\Xi_{2i}\,d\Xi_{1i} \nn\\
&\qquad -\Xi_{1i}\,d\Xi_{2i} +2\Sigma_{2i}\,d\Sigma_{1i} -\Sigma_{1i}\,d\Sigma_{2i} \nn\\
&\qquad\quad +2\Sigma_{1i}\Xi_{1i}\,d\Xi_{1i} -2\Xi_{1i}^2\,d\Sigma_{1i}\Big\}\, ,
\end{align}
in terms of the primary and secondary hairs of the three dilatonic and three axionic scalar fields.
For independent electric and magnetic charge parameters, these scalar hairs arise from the leading
and subleading coefficients of the asymptotic expansions of these scalar fields at infinity
($\cos\theta=0$):
\begin{align}
\varphi_i &\simeq \frac{\Sigma_{1i}}{r} +\frac{\Sigma_{2i}}{r^2} +O(r^{-3})\, ,\nn\\
\chi_i &\simeq \frac{\Xi_{1i}}{r} +\frac{\Xi_{2i}}{r^2} +O(r^{-3})\, , \nn
\end{align}
where the explicit expressions for the various coefficients can be obtained via the Taylor expansion
of Eq. \eqref{eq:gfs}:
\be\begin{aligned}
\Sigma_{1i} &= 2m(1 -\mu_1 +\eta_{1i}) -2n_0(\mu_2 +\eta_{2i})\, ,\\
\Xi_{1i} &= 2(m\xi_{1i} -n_0\xi_{2i})\, , \\
\Xi_{2i} &= 2n_0(n_0\xi_{1i} +m\xi_{2i}) -4(m\xi_{1i} -n_0\xi_{2i}) \\
 &\quad \times (m\eta_{1i} -n_0\eta_{2i}) +4\big(m^2+n_0^2\big)\xi_{3i} \, , \\
\Sigma_{2i} &= 4(m\mu_1 +n_0\mu_2)(m\mu_1 +n_0\mu_2 -m) \\
 &\quad -2n_0(n_0\mu_1 -m\mu_2) -2(m\nu_2 -n_0\nu_1)^2 \\
 &\quad -2(m\eta_{1i} -n_0\eta_{2i})^2 +2n_0(n_0\eta_{1i} +m\eta_{2i}) \\
 &\qquad +2(m^2+n_0^2)(1 +2\eta_{3i} -\cC)\, .
\end{aligned}\ee
In the four-charge limit \cite{2611.13151}, the scalar contribution completely vanishes.

Finally, let us address the tension-length terms in the first law. Although the explicit
expressions for both thermodynamic lengths can be directly computed from the first law, the
calculation is very tedious in the general eight-charge case, and their expressions would not
be very concise. An economical strategy is to first consider the simpler case with $K=\Xi$,
namely, without treating $K$ as a variable, as in Ref. \cite{2611.41150}. One can
find that in this case the conical defects have no net effect on the first law (see below),
and the corresponding Smarr relation is also obeyed. Then one can establish some simple
relationships between the thermodynamic quantities in the two cases ($K=\Xi$ and arbitrary $K$).
After this, using the first law and the Smarr relation in the case ($K=\Xi$), one can easily
get the thermodynamic lengths as
\be
\lambda_{\pm} = 2(TS -2\cV\cP)\frac{\sqrt{K\Xi_{\mp}}}{\Xi} \, ,
\ee
in which
\be
TS -2\cV\cP = \frac{\sqrt{\Xi}}{2\sqrt{K}}(r_+ -m) +(\Xi-1)M \, .
\ee
By checking the differential and homogeneous relations:
\bea
\lambda_+d\mu_+ +\lambda_-d\mu_- &=& \frac{TS -2\cV\cP}{2}\Big(\frac{d\Xi}{\Xi}
 -\frac{dK}{K}\Big) \, ,\nn\\
\lambda_+\mu_+ +\lambda_-\mu_- &=& (TS -2\cV\cP) \Big[1 -\sqrt{K} \nn\\
&& \times\frac{\sqrt{\Xi_+} +\sqrt{\Xi_-}}{2\Xi}\Big] \, , \nn
\eea
one can see that the total contribution from the cosmic string's tension-length terms has no net
impact on the first law only when $K=\Xi$. As in the C-metric case, the $\lambda_+\mu_+ +\lambda_-
\mu_-$ term does not enter the Smarr relation although it does not vanish in general.

A comparison of our work with that of Refs. \cite{2611.36471,2611.41150} is in order. First,
our general nonextremal solution has thirteen independent solution parameters.
Restricting it to the case of vanishing total NUT charge ($N=0$) reduces this number to twelve.
For this case, we work out the thermodynamics in full and include both the $XdY$ term from the
scalar fields and the conical defect work terms in the first law. The solutions in
Refs. \cite{2611.36471,2611.41150} have eleven independent solution parameters with $N=0$.
The $XdY$ term has also been considered in Ref. \cite{2611.41150}, but the impact of conical defects
on the first law has not been addressed. The first law of Ref. \cite{2611.36471} is quite questionable
because the $XdY$ term is absent there, even though the authors considered the discretization of the
spindle. In short, their solutions have fewer independent parameters than ours, and their
thermodynamic analysis is more limited than ours. In addition, we study the separability of
the Hamilton-Jacobi and massless Klein-Gordon equations and the conformal symmetry, neither of
which is discussed in Refs. \cite{2611.36471,2611.41150}.

\section{Separability and conformal Killing-St\"{a}ckel tensor}

We now examine the separability of the Hamilton-Jacobi equation and the massless Klein-Gordon equation
in the absence of a total NUT charge, leaving the Nutty case for a separate study. The inverse
metric in the Einstein frame for $ds^2$ given by Eq. \eqref{ms1} can be written as
\begin{align}
\sqrt{W}\, \p_s^2 =& \Delta(r)\p_r^2 +\Dta\p_{\theta}^2 +\frac{K}{\sta2}\p_{\phi}^2 \nn \\
\label{eq:ing}
& +\frac{\Xi}{g^2}\Big[\frac{1}{1 +g^2\bK(r)} -\frac{1}{\Dta}\Big]\p_t^2 \\
& -\frac{\big\{2\omega(r)\sqrt{\Xi}\p_t +a\big[1 +g^2\bK(r)\big]
 \sqrt{K}\p_{\phi}\big\}^2}{\Delta(r) \big[1 +g^2\bK(r)\big]} \nn\\
\equiv & \big[r^2 +(a\cos\theta +n_0)^2\big]\p_{\hat{s}}^2 \, , \nn
\end{align}
where $\p_{\hat{s}}^2$ is the inverse metric in the string frame. The corresponding metric
in the string frame is related to that in the Einstein frame by $d\hat{s}^2 = \big[r^2
+(a\cos\theta +n_0)^2\big]ds^2/\sqrt{W}$.

One can construct a rank-two conformal Killing-St\"{a}ckel tensor as follows (see also Refs.
\cite{PRD90-025029,CQG27-205009,JHEP1012152})
\bea
\cK^{\mu\nu}\p_{\mu}\p_{\nu} &=& \frac{r^2}{r^2 +(a\cos\theta +n_0)^2}
 \Big(\Dta\p_{\theta}^2 +\frac{K}{\sta2}\p_{\phi}^2 \nn\\
&& -\frac{\Xi\p_t^2}{g^2\Dta}\Big) +\frac{(a\cos\theta +n_0)^2}{r^2 +(a\cos\theta +n_0)^2} \nn\\
&&\times\bigg\{\Delta(r)\p_r^2  +\frac{\Xi\p_t^2}{g^2\big[1 +g^2\bK(r)\big]} \\
&& -\frac{\big\{2\omega(r)\sqrt{\Xi}\p_t +a\big[1 +g^2\bK(r)\big]
 \sqrt{K}\p_{\phi}\big\}^2}{\Delta(r)\big[1 +g^2\bK(r)\big]} \bigg\} \, , \nn
\eea
which is responsible for the separability of the Hamilton-Jacobi and massless Klein-Gordon
equations.

The right-hand side of Eq. \eqref{eq:ing} separates into a purely radial part and a purely
angular part. Consequently, the Hamilton-Jacobi equation $g^{\mu\nu}\p_\mu\cS\p_\nu\cS = 0$
admits the separation ansatz:
\be
\cS = -Et +j\phi +\cS_r +\cS_{\theta}\, ,
\ee
where $E$ and $j$ are the conserved energy and azimuthal angular momentum of a test particle.
Inserting this ansatz gives
\begin{align}
-\cK &= \Dta\Big(\frac{d\cS_{\theta}}{d\theta}\Big)^2
 +\frac{j^2K}{\sta2} -\frac{E^2\Xi}{g^2\Dta}\, ,\\
\cK &= \Delta(r)\Big(\frac{d\cS_r}{dr}\Big)^2
 +\frac{E^2\Xi}{g^2\big[1 +g^2\bK(r)\big]} \nn\\
&\quad -\frac{\big\{2\omega(r)\sqrt{\Xi}E -ja\big[1 +g^2\bK(r)\big]
 \sqrt{K}\big\}^2}{\Delta(r)\big[1 +g^2\bK(r)\big]} \, ,
\end{align}
with $\cK$ being the separation constant. The corresponding quadratic quantity is conserved
along null geodesics.

For the massless Klein-Gordon equation $\Box\Phi = 0$, using the determinant $\sqrt{-g} = \sqrt{W}
\sin(\theta)/\sqrt{\Xi{}K}$ and the separation ansatz $\Phi = e^{-I\varpi{}t +Im\phi}R(r)S(\theta)$
for the scalar field, one can get
\bea
-\lambda &=& \frac{[\Delta(r)R^{\prime}(r)]^{\prime}}{R(r)}
 -\frac{\varpi^2\Xi}{g^2\big[1 +g^2\bK(r)\big]} \nn\\
&& +\frac{\big\{2\omega(r)\sqrt{\Xi}\varpi
 -ma\big[1 +g^2\bK(r)\big]\sqrt{K}\big\}^2}{\Delta(r)\big[1 +g^2\bK(r)\big]} \, , \\
\lambda &=& \frac{[\Dta\sin(\theta)S^{\prime}(\theta)]^{\prime}}{\sin(\theta)S(\theta)}
 -\frac{m^2K}{\sta2} +\frac{\varpi^2\Xi}{g^2\Dta} \, , \nn
\eea
where $\lambda$ is the separation constant. Separability of massive geodesic motion in these
coordinates additionally requires $\sqrt{W}$ to be a sum of radial and angular functions, which
is possible only in the pairwise equal-charge case \cite{2611.13151}.

\section{Conclusions}
\label{sec:conclusions}

In this paper, we have constructed a general nonextremal rotating NUT-AdS black hole solution
with eight independent electromagnetic charges in four-dimensional gauged STU supergravity.
Including the mass, rotation, and NUT charge parameters, the cosmological constant, and the
variable $K$, we count thirteen independent solution parameters in our nonextremal solution,
more than in Refs. \cite{2611.36471,2611.41150}. The metric, the four gauge potentials
and their duals, and the six scalar fields are presented explicitly in a compact manner, with
the charge-dependent coefficients collected in Appendix \ref{app:coeffs}. The general solution
encompasses several previously known black hole geometries, including the Kerr-NUT-AdS, ungauged
eight-charge rotating, static eight-charge AdS, and four-charge rotating AdS black holes.

In the absence of a total NUT charge, we have studied its thermodynamics in full in the
extended phase space, giving the thermodynamic quantities, the first law including the scalar
contribution $XdY$ and the impact of the conical defect, and the Smarr relation. We have also
shown that the Hamilton-Jacobi and massless Klein-Gordon equations are separable and obtained
the corresponding rank-two conformal Killing-St\"{a}ckel tensor.

The next task is to investigate the thermodynamics of our general solution with a nonzero total NUT
charge, which can be treated either using our bi-hair formalism \cite{PRD100-101501,2606.03958v3}
or using the Misner charge scheme. Another interesting topic for future research is to extend the present
solution to include an independent acceleration parameter.\footnote{Our initial submission
to the arXiv server on 2/12/2026 remains on hold for unknown reasons. When our revision was
nearly complete, a preprint \cite{2612.41312} appeared claiming that the final solution with
the acceleration parameter had been found with extensive use of Claude (Anthropic).
We need to check whether our solution is included as a special case of that 13-parameter solution.}

\medskip
\noindent\textit{Note added.}---The solution without a total NUT charge presented in this article
was first obtained by brute force in February 2015. Its extension to
include a nonzero total NUT charge was subsequently constructed, but its angular quartic function
was only satisfactorily factorized in 2018. We postponed publication of our solutions only because
their thermodynamics in the presence of conical defects had not been satisfactorily addressed until recently.
While our draft was being prepared, two preprints \cite{2611.36471,2611.41150} appeared in which
the authors independently obtained eight-charge rotating AdS black hole solutions with fewer
independent solution parameters than ours. Both preprints prompted us to present our results.
While Ref. \cite{2611.36471} focuses on the global structure, near-horizon geometries and spindle
solutions, Ref. \cite{2611.41150} systematically studies various consistent truncations and
thermodynamic properties. Our solution is more general in that it includes a nonzero total
NUT parameter. We also investigate its symmetry and the separability of the Hamilton-Jacobi
and massless Klein-Gordon equations.

\begin{acknowledgments}
This work is supported by the National Natural Science Foundation of China (NSFC) under Grants
No. 12675077, No. 12375053, and No. 11275157, by the China Scholarship Council (CSC), and by the Sichuan
Science and Technology Program under Grant No. 2026NSFSC0021.
\end{acknowledgments}

\onecolumngrid

\appendix

\section{Explicit expressions for auxiliary coefficients}
\label{app:coeffs}

In this appendix, we give the explicit expressions for the charge-dependent coefficients entering
the metric, gauge potentials, and scalar fields of our solution in Sec. \ref{sec:solution}. Our
notation mostly follows that of Ref. \cite{PRD90-025029} with slight modifications. For
compactness, we introduce the products
\be
Cq_{1234} = Cq_1Cq_2Cq_3Cq_4 \, ,\quad Sq_{1234} = Sq_1Sq_2Sq_3Sq_4 \, , \quad
Cp_{1234} = Cp_1Cp_2Cp_3Cp_4 \, ,\quad Sp_{1234} = Sp_1Sp_2Sp_3Sp_4 \, ,
\ee
where $Cq_I=\cosh\delta_I$, $Sq_I=\sinh\delta_I$, $Cp_I=\cosh\gamma_I$, and $Sp_I=\sinh\gamma_I$
($I=1,2,3,4$). In the sums below, $I$, $J$, and $K$ range from 1 to 4, unless specified otherwise.

The coefficients $\mu_1$, $\mu_2$, $\nu_1$, $\nu_2$, $\cC$, and $\cD$ appearing in Eq. \eqref{eq:UVL}
are given by
\be\label{eq:app-mu1}
\mu_1 = \frac{1}{2} +\frac{1}{2}\Big(1 +\sum_{I=1}^4 Sp_I^2\Big)\Big(1 +\sum_{I=1}^4 Sq_I^2\Big)
 -\sum_{I=1}^4 Sp_I^2Sq_I^2 \, ,
\ee
\begin{align}
&\mu_2 = \sum_{I=1}^4 Cq_ISq_I\Big(Cp_{1234}\frac{Sp_I}{Cp_I}
 -\frac{Cp_I}{Sp_I}Sp_{1234}\Big) \, , \qquad
\nu_1 = \sum _{I=1}^4 Cp_ISp_I\Big(Sq_{1234}\frac{Cq_I}{Sq_I}
 -\frac{Sq_I}{Cq_I}Cq_{1234}\Big) \, , \\
&\nu_2 = (Cp_{1234} -Sp_{1234})(Cq_{1234} -Sq_{1234})
 +Cq_{1234}\sum_{I<J}\frac{Sq_ISq_J}{Cq_ICq_J}\Big(Sp_{1234}\frac{Cp_ICp_J}{Sp_ISp_J}
 -\frac{Sp_ISp_J}{Cp_ICp_J}Cp_{1234}\Big) \, ,
\end{align}
\be
\cD = Cp_{1234}Sq_{1234} +Cq_{1234}\Big(Sp_{1234}
 +Cp_{1234}\sum_{I<J}\frac{Sp_ISp_JSq_ISq_J}{Cp_ICp_JCq_ICq_J}\Big) \, .
\ee
and
\begin{align}\label{eq:app-C}
\cC &= \Big(1 +\sum_{I=1}^4 Sp_I^2\Big)\Big(1 +\sum_{I=1}^4 Sq_I^2\Big)
 +\Big(1 +\sum_{I=1}^4 Sp_I^2\Big)\sum_{I<J} Sq_I^2Sq_J^2
 +\Big(1 +\sum_{I=1}^4 Sq_I^2\Big)\sum _{I<J} Sp_I^2Sp_J^2 \nn \\
&\quad +\sum_{I=1}^4 Sp_I^2Sq_I^2 +2\sum_{I<J}\Big(Cq_{1234}Sq_{1234}
\frac{Cp_ICp_JSp_ISp_J}{Cq_ICq_JSq_ISq_J}
 +Sq_{1234}^2\frac{Sp_I^2Sp_J^2}{Sq_I^2Sq_J^2} +Sp_I^2Sp_J^2Sq_I^2Sq_J^2 \nn \\
&\quad +Cp_ICp_JSp_ISp_JCq_ICq_JSq_ISq_J\Big) -\nu_1^2 -\nu_2^2 \, .
\end{align}

For the gauge potentials in Eqs. \eqref{eq:gps1} and \eqref{eq:gps2}, the coefficients $\tD_I$
and $\tC_I$ entering Eq. \eqref{eq:pfs} are given by
\be\label{eq:apDd}
\tD_I = Sq_I^2Cp_{1234}\frac{Sp_I}{Cp_I} -\frac{Cp_I}{Sp_I}Sp_{1234}Cq_I^2 \, ,
\ee
\be
\tC_{IJ} = 2\big(1 +2Sq_I^2\big)Sp_{1234}\bigg[Sp_{1234}\Big(2 +\sum_{K=1}^4 \frac{1}{Sp_K^2}
 -\frac{1}{Sp_J^2}\Big)\frac{Cp_J}{Sp_J} -\frac{1 +2Sp_J^2}{Cp_JSp_J}Cp_{1234}\bigg]
 +2Sq_I^2Cp_JSp_J\Big(1 +\sum_{K=1}^4 Sp_K^2\Big) \, ,
\ee
and
\begin{align}\label{eq:apCd}
\tC_I &= (Sq_{1234} -Cq_{1234})\tC_{II} +2Sq_{1234}Cp_ISp_I\Big(2 +\sum_{J=1}^4 Sp_J^2\Big)
 +\sum_{J\not=I}\Big(Cq_{1234}\frac{Sq_ISq_J}{Cq_ICq_J}
 -\frac{Cq_ICq_J}{Sq_ISq_J}Sq_{1234}\Big)\tC_{IJ} \nn \\
&\quad +2\sum_{J\not=I} Cp_JSp_J\bigg[\big(Sp_I^2 +Sp_J^2\big)Cq_{1234}\frac{Sq_ISq_J}{Cq_ICq_J}
 -\frac{Cq_ICq_J}{Sq_ISq_J}Sq_{1234}\Big(\sum_{K=1}^4 Sp_K^2 -Sp_I^2 -Sp_J^2\Big)\bigg] \, .
\end{align}

The charge coefficients $\rho_{kI}$ and $\pi_{kI}$ defined in Eq. \eqref{eq:cds} have the explicit
forms:
\begin{align}\label{eq:app-rho}
\rho_{1I} = 2\frac{\p\mu_1}{\p\delta_I} = 2Cq_ISq_I\Big(1 -2Sp_I^2 +\sum_{J=1}^4 Sp_J^2\Big) \, ,
\quad
\rho_{2I} = 2\frac{\p\mu_2}{\p\delta_I} = 2\big(1+2Sq_I^2\big)\Big(Cp_{1234}\frac{Sp_I}{Cp_I}
 -\frac{Cp_I}{Sp_I}Sp_{1234}\Big) \, ,
\end{align}
and
\begin{align}\label{eq:app-pi2}
&\pi_{1I} = -2\frac{\p\nu_1}{\p\delta_I} = 2(Cq_{1234} -Sq_{1234})Cp_ISp_I
 +2\sum_{J\not=I}Cp_JSp_J\Big(Cq_{1234}\frac{Sq_ISq_J}{Cq_ICq_J}
  -\frac{Cq_ICq_J}{Sq_ISq_J}Sq_{1234}\Big) \, , \\
&\pi_{2I} = -2\frac{\p\nu_2}{\p\delta_I} = 2\sum_{J\not=I}\Big(Cp_{1234}\frac{Sp_ISp_J}{Cp_ICp_J}
 -\frac{Cp_ICp_J}{Sp_ISp_J}Sp_{1234}\Big)\Big(Cq_{1234}\frac{Sq_J}{Cq_J}
 -\frac{Cq_J}{Sq_J}Sq_{1234}\Big) \nn \\
&\qquad\qquad\qquad\quad -2(Cp_{1234} -Sp_{1234})\Big(Cq_{1234}\frac{Sq_I}{Cq_I}
 -\frac{Cq_I}{Sq_I}Sq_{1234}\Big) \, .
\end{align}

The dilaton-axion scalar fields in Eq. \eqref{eq:gfs} are specified by the coefficients $\xi_{ki}$
and $\eta_{ki}$ in Eq. \eqref{eq:sfs}. For the scalar coefficients below, $i=1,2,3$, and sums over
$j\ne i$ run over $j=1,2,3$ excluding $i$. The coefficients $\xi_{ki}$ entering the axions are
\begin{align}\label{eq:app-xi1}
\xi_{1i} &= Sq_{1234}\frac{Cq_iCq_4}{Sq_iSq_4}\Big(\frac{Cp_iSp_iSq_i}{Cq_i}
 +\frac{Cp_4Sp_4Sq_4}{Cq_4} +\sum_{j\not=i} \frac{Cp_jSp_jCq_j}{Sq_j}\Big) \nn \\
&\quad -Cq_{1234}\frac{Sq_iSq_4}{Cq_iCq_4}\Big(\frac{Cp_iSp_iCq_i}{Sq_i}
 +\frac{Cq_4Cp_4Sp_4}{Sq_4} +\sum_{j\not=i} \frac{Cp_jSp_jSq_j}{Cq_j} \Big) \, ,
\end{align}
\begin{align}
\xi_{2i} &= (Cq_{1234} -Sq_{1234})\Big(Cp_{1234}\frac{Sp_iSp_4}{Cp_iCp_4}
 -\frac{Cp_iCp_4}{Sp_iSp_4}Sp_{1234}\Big)
 +(Cp_{1234} -Sp_{1234})\Big(Sq_{1234}\frac{Cq_iCq_4}{Sq_iSq_4}
  -\frac{Sq_iSq_4}{Cq_iCq_4}Cq_{1234}\Big) \nn \\
&\quad +Cp_{1234}Cq_{1234}\Big(\frac{Sq_iSp_4}{Cq_iCp_4} +\frac{Sp_iSq_4}{Cp_iCq_4}\Big)
\sum_{j\not=i}\frac{Sp_jSq_j}{Cp_jCq_j}
 -Cp_{1234}Sq_{1234}\frac{Cq_iSp_4}{Sq_iCp_4}\sum_{j\not=i} \frac{Cq_jSp_j}{Cp_jSq_j} \nn \\
&\quad -Cq_{1234}Sp_{1234}\frac{Cp_4Sq_i}{Cq_iSp_4}\sum_{j\not=i} \frac{Cp_jSq_j}{Cq_jSp_j} \, ,
\end{align}
and
\begin{align}
\xi_{3i} &= -Sq_{1234}\Big(Cp_iSp_iCp_4^2\frac{Cq_4}{Sq_4} +\frac{Cq_i}{Sq_i}Cp_i^2Cp_4Sp_4\Big)
 -Cq_{1234}\Big(Cp_iSp_iSp_4^2\frac{Sq_4}{Cq_4} +\frac{Sq_i}{Cq_i}Sp_i^2Cp_4Sp_4\Big) \nn \\
&\quad +\frac{Cp_{1234}Sp_{1234}}{Cp_iSp_iCp_4Sp_4}\sum_{j\not=i}
 \Big(Cq_{1234}\frac{Sp_jSq_j}{Cp_jCq_j} +\frac{Cp_jCq_j}{Sp_jSq_j}Sq_{1234}\Big) \, .
\end{align}
The corresponding coefficients $\eta_{ki}$ entering the dilatons are
\be\begin{aligned}\label{eq:app-eta3}
\eta_{1i} &= -1 +\big(1 +Sp_i^2 +Sp_4^2\big)\Big(1 +\sum_{j\not=i} Sq_j^2\Big)
 -\sum_{j\not=i} Sp_j^2Sq_j^2
 +\frac{Sq_{1234}^2}{Sq_i^2Sq_4^2}\sum_{j\not=i} \frac{Sp_j^2}{Sq_j^2} \, , \\
\eta_{2i} &= 2\sum_{j\not=i}Cq_jSq_j\Big(Sp_{1234}\frac{Cp_j}{Sp_j}
 -\frac{Sp_j}{Cp_j}Cp_{1234}\Big) \, , \\
\eta_{3i} &= \Big(\frac{Cq_{1234}Sp_{1234}}{Cq_iSp_iCq_4Sp_4}
 +\frac{Cp_{1234}Sq_{1234}}{Cp_iSq_iCp_4Sq_4}\Big)^2
 +\Big(Cq_{1234}\frac{Sp_iSp_4}{Cq_iCq_4} +\frac{Cp_iCp_4}{Sq_iSq_4}Sq_{1234}\Big)^2 \\
&\quad -\frac{Sq_{1234}^2}{Sq_i^2Sq_4^2} -\frac{Sp_{1234}^2}{Sp_i^2Sp_4^2}
 +\sum_{j\not=i} Sp_j^2Sq_j^2 \, .
\end{aligned}\ee
The expressions with vanishing individual charge parameters are understood by canceling common
factors before taking the corresponding limits.

\twocolumngrid

\end{document}